\documentclass[aps,prl,twocolumn,superscriptaddress,longbibliography,floatfix]{revtex4-2}

\usepackage{graphicx}
\usepackage{amsmath,amssymb}
\usepackage{bm}
\usepackage{xcolor}
\usepackage[colorlinks=true,linkcolor=blue,citecolor=blue,urlcolor=blue]{hyperref}

\newcommand{\kT}{k_{\mathrm B}T}
\newcommand{\RAs}{R_{\mathrm A}^{2}}

\begin{document}

\title{Tangentially driven polymer segment as a passive extruded chain}

\author{Ehsan Irani}
\email[Contact author: ]{ehsan.irani@helmholtz-hzi.de}
\affiliation{Department of Systems Immunology, Helmholtz Centre for Infection Research, Braunschweig, Germany}

\date{\today}

\begin{abstract}
A uniform tangential drive only slides the interior of an overdamped, inextensible polymer along its contour. Yet in simulations a driven segment with passive polymer ahead is compact. Its size grows with length more slowly than an ideal chain's and is the same on a ring as on an open chain. We show that the polymer ahead holds the leading junction, where the segment forms as a passive chain extruded faster than it relaxes. An undriven chain fed at the sliding rate builds much the same segment, and its osmotic pressure gives an estimate of the size once the path of the junction is known.
\end{abstract}

\maketitle

Many active polymers are driven tangentially, by a force that points along their backbone. Molecular motors propel cytoskeletal filaments along their axis, and filamentous bacteria and worms move along their own length~\cite{winkler2020,locatelli2021}. Often only part of a polymer is active, such as the part of a filament that carries motors~\cite{foglino2019,jaiswal2026} or an active stretch of chromatin~\cite{goychuk2023}. The activity can also change in strength and sign along the contour~\cite{malgaretti2025}. The simplest case is one driven segment in an otherwise passive polymer. In the overdamped limit a tangential drive only slides the interior of a chain along its contour~\cite{bianco2018,iseleholder2015,philipps2022,peterson2020,philipps2022b,winkler2025}. Yet such a segment is reported to be compact~\cite{vatin2024,jaiswal2026} or folded~\cite{anand2018}.

\begin{figure}[!tb]
  \includegraphics[width=\columnwidth]{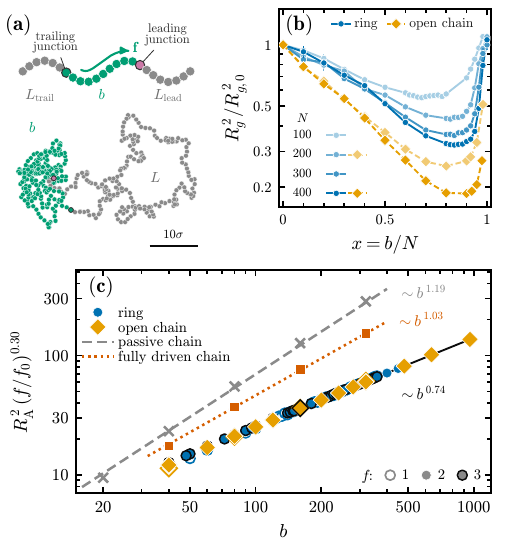}
  \caption{\label{fig:object}Polymers with one driven segment and their sizes. (a) An open chain with a driven segment of $b$ beads (arrow: the drive $\mathbf{f}$) between passive tails of $L_{\mathrm{trail}}$ and $L_{\mathrm{lead}}$ beads, and a simulated ring ($N = 400$, $b = 200$, $f = 2$) with its passive loop of $L$ beads. (b) Squared gyration radius of the whole polymer relative to its passive value, at $f = 2$; open chains have equal tails. (c) Segment size $\RAs$ times $(f/f_0)^{0.30}$ (exponent fitted, $f_0 = 2$), in $\sigma^2$, for loops and tails of at least $40$ beads. Solid line: fit to open chains with $40$-bead tails at $f = 2$ over $b = 160$--$960$. Passive chain: $b$ consecutive beads of a longer one, not rescaled. Fully driven chain: $f = 2$.}
\end{figure}

In models of chromatin, isotropic active forces expand the more active segments of a flexible chain~\cite{goychuk2023}, whereas in models of active polymers a tangential drive can make a chain more compact~\cite{bianco2018,locatelli2021}. We measure compactness by the exponent with which the squared gyration radius grows with the number of beads, about $1.2$ for a swollen coil, $1$ for an ideal chain and $2/3$ for a globule held together by attraction. Fully driven linear chains are more compact than passive ones~\cite{bianco2018,malgaretti2024}, but their exponent stays close to $1$ even at strong drive~\cite{bianco2018}.

Stronger compaction is known for chains whose leading end, the end towards which the drive points, is stopped. Pinned there at strong drive, a flexible chain has an exponent of about $0.76$~\cite{wu2025}, whereas pinned at its trailing end it is stretched~\cite{wu2025,li2024}. A stiff chain pinned at its leading end winds into a helix~\cite{wang2022}, much as an elastic rope or a viscous thread coils when it is fed onto a plate~\cite{habibi2007,maleki2004}. The compaction of the pinned flexible chain is surprising, because no attraction is present and its exponent matches none of the equilibrium values. What sets this exponent remains open~\cite{wu2025}. Inside a passive polymer, however, a driven segment has only passive polymer ahead, which is free to move. How does a drive that only slides a chain along its contour compact a segment that nothing rigid stops?

In this Letter we show that such a segment behaves as a passive chain extruded faster than it relaxes. When the drive merely slides the beads along the contour, it can change the shape of the polymer only through the segment's two junctions. At the leading one, where the segment joins the passive polymer ahead [Fig.~\ref{fig:object}(a)], this polymer keeps the junction from advancing with the arriving beads, so that they make new contour there. The size of each stretch of this contour is set by the time since it emerged, as in models of chromatin loops extruded faster than they relax~\cite{starkov2021,chan2024}. The sliding~\cite{bianco2018,iseleholder2015,philipps2022,peterson2020,philipps2022b,winkler2025} and the role of a chain's leading end~\cite{li2023head} are known. We identify the junction as the source of the extruded chain, a picture that also accounts for the chain pinned at its leading end~\cite{wu2025}. On rings and open chains the driven segment has the same size at equal length, and its compactness depends on whether its leading junction is free, held by passive polymer or pinned. An undriven chain fed at the sliding rate through a nozzle held by a passive tail builds much the same segment. The osmotic pressure of this chain gives an estimate of the size when the junction is pinned and, given the junction's recorded path, when it is held.

We consider an unknotted bead--spring ring or an open chain of $N$ beads in three dimensions, on which a segment of $b$ contiguous beads is driven. The other beads are passive and form one loop on a ring ($N \leq 500$) or two tails on an open chain ($N \leq 1040$) [Fig.~\ref{fig:object}(a)]. Each driven bead is pushed by a force of constant magnitude $f$ along the local tangent to the backbone~\cite{bianco2018,locatelli2021,ayoubi2026}. On bead $i$ this force is $f\,\hat{\bm t}_i$ with the tangent $\hat{\bm t}_i = (\hat{\bm u}_{i-1} + \hat{\bm u}_i)/|\hat{\bm u}_{i-1} + \hat{\bm u}_i|$, where $\hat{\bm u}_i$ is the unit vector along the bond from bead $i$ to bead $i+1$. We use the bead diameter $\sigma$, the bead mass $M$ and $\kT$ as units, so that $f$ equals the P\'eclet number $f\sigma/\kT$, which we vary from $1$ to $3$.

Both polymers are of the Kremer--Grest type~\cite{kremer1990}, with FENE bonds ($k = 30\,\kT/\sigma^2$, $R_0 = 1.6\,\sigma$) of mean length $\ell = 1.01\,\sigma$ and a WCA repulsion ($\epsilon = \kT$) between all beads. Successive bonds also carry a bending energy $\kappa_\theta(1-\hat{\bm u}_{i-1}\cdot\hat{\bm u}_i)$, with $\kappa_\theta = 1\,\kT$. The beads follow underdamped Langevin dynamics with a friction coefficient $\gamma = 2$ (see Supplemental Material~\cite{SMletter}\nocite{greener2024,leimkuhler2013,lamura2026,dehnen2012,danisch2021} for the protocol), and we neglect hydrodynamic interactions as in our earlier work~\cite{ayoubi2026}. Inertia may matter at this friction, because it swells strongly driven chains~\cite{fazelzadeh2023} and a bead moving at $f/\gamma$ travels up to $0.75\,\sigma$ within the momentum relaxation time $M/\gamma$. We therefore measure size and tension again without inertia, using overdamped Langevin dynamics at the same friction and temperature.

With a driven segment the whole polymer shrinks, and its size passes through a minimum as the driven fraction $x = b/N$ grows [Fig.~\ref{fig:object}(b)], as on the rings of our earlier work~\cite{ayoubi2026}. At the minimum most of the polymer is the segment, which is compact when it lies inside enough passive polymer (Movie~S1). Its size, the squared gyration radius $\RAs$ about its own centroid, grows as $b^{\,p}$ with $p = 0.74$ for segments of $160$ to $960$ beads on open chains. It falls with the force roughly as $f^{-\alpha}$, with $\alpha\simeq0.3$ [Fig.~\ref{fig:object}(c)]. Segments on rings have the same size at equal $b$. The exponent $p$ lies between those of an ideal chain and a globule, whereas for a fully driven chain it stays close to $1$~\cite{bianco2018}. Both $p$ and $\alpha$ are effective exponents over less than a decade, but $p$ hardly changes with the force or the length of the passive tails.

\begin{figure}[!t]
  \includegraphics[width=\columnwidth]{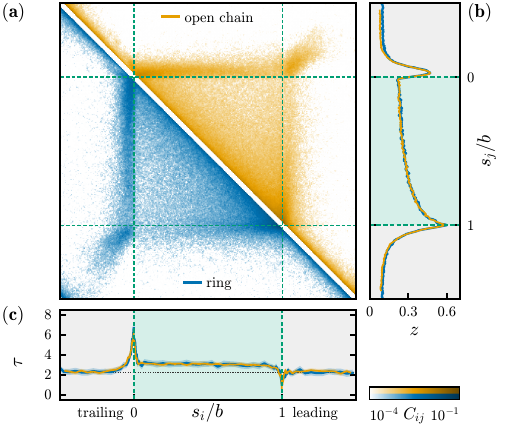}
  \caption{\label{fig:ends}Contacts and bond tension along the segment. Ring and open chain with $N = 400$, $b = 200$, $f = 2$; $s_i/b$ and $s_j/b$ run from the trailing junction ($0$) to the leading one ($1$), and green marks the driven segment, grey the passive polymer. (a) Contact probability $C_{ij}$ (distance below $1.5\,\sigma$, $|i-j| \ge 5$). (b) Contacts per bead, $z = \sum_j C_{ij}$. (c) Bond tension $\tau$, in $\kT/\sigma$: the mean force with which a bond pulls its two beads together, net of their repulsion. Dotted: a bond inside a passive chain.}
\end{figure}

Inside, the segment looks as if the drive pressed it against the polymer ahead. Its contact map shows one dense domain bounded at the two junctions [Fig.~\ref{fig:ends}(a)], and the number of contacts per bead is highest at the leading one [Fig.~\ref{fig:ends}(b)]. A segment so pressed would pass each bead's push on to the next, so that its bond tension $\tau$ would fall along it by an amount of order $bf$. Instead, the tension is flat [Fig.~\ref{fig:ends}(c)], so no compression adds up along the segment. At its junctions the segment pulls the passive polymer behind it and pushes the one ahead with a force of the order of a single bead's drive. The passive polymer just behind the segment touches mainly driven beads (Sec.~S2), which gives a stripe of contacts along the trailing junction and a peak behind it [Fig.~\ref{fig:ends}(a,b)].

\begin{figure}[!tb]
  \includegraphics[width=\columnwidth]{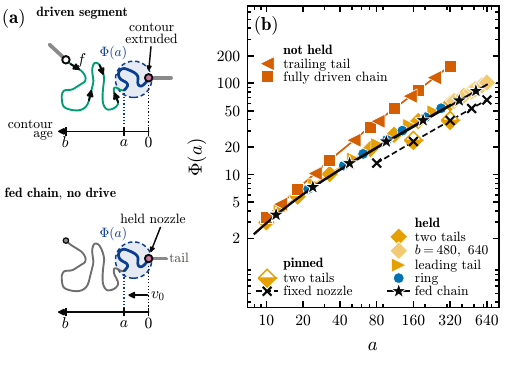}
  \caption{\label{fig:test}Age function of driven segments and of the fed chain. (a) The driven segment and the fed chain, fed at the rate $v_0$ through a nozzle held by a passive tail; $\Phi(a)$ is the squared gyration radius of the $a$ youngest beads (navy). Circles: leading junction and nozzle (pink), trailing junction (open), oldest fed bead (grey). (b) $\Phi(a)$, in $\sigma^2$, at $f = 2$, with the leading junction or nozzle held, not held or pinned. Segments have $b = 320$, between two $40$-bead tails (pale: $b = 480$ and $640$) or with a single tail; rings have $b = 400$ and $450$ ($N = 500$), fed chains $b = 320$ and $640$. Pinned: whole segments and whole fed chains with a fixed nozzle, at $a = b$.}
\end{figure}

The tension is flat because the drive on each bead balances the friction of sliding along the contour. We label the beads by $s$, increasing towards the leading junction. Without inertia a driven bead at $\bm r(s, t)$ obeys $\gamma\,\partial_t \bm r\big|_{s} = f\hat{\bm t} + \bm F_{\mathrm p} + \bm\xi$, where $\bm F_{\mathrm p}$ is the sum of the bond, excluded-volume and bending forces and $\bm\xi$ the thermal noise. Suppose the beads slide along the contour at the sliding rate $v_0$, in beads per unit time. The place on the contour that bead $s$ passes at time $t$ then has the sliding coordinate $\tilde s = s + v_0 t$ and the position $\bm R(\tilde s, t) = \bm r(s, t)$. The bead moves with the contour and slides along it, so its velocity is $\partial_t \bm r\big|_{s} = \partial_t \bm R\big|_{\tilde s} + v_0\,\partial_{\tilde s}\bm R$. In the continuum limit of a chain with fixed bond length $\ell$ the drive is $f\hat{\bm t} = (f/\ell)\,\partial_{\tilde s}\bm R$. It balances the friction of sliding, $\gamma v_0\,\partial_{\tilde s}\bm R$, exactly when $v_0 = f/(\gamma\ell)$, and the equation of motion becomes
\begin{equation}
  \gamma\,\partial_t \bm R\big|_{\tilde s} = \bm F_{\mathrm p}[\bm R] + \bm\xi .
  \label{eq:frame}
\end{equation}
With this mapping the contour evolves under passive forces alone, and the drive enters only through $v_0$.

Equation~(\ref{eq:frame}) describes a passive chain even with excluded volume and bending. The drive can therefore change the shape of the polymer only through the places where its driven contour begins and ends, as is known for phantom chains~\cite{winkler2025,du2026}. A fully driven ring has no such place and should keep its passive size. In Fig.~\ref{fig:object}(b) such rings ($x=1$) are at most a tenth larger. Without inertia our fully driven rings nearly keep their passive size (Sec.~S4). At stronger drive short fully driven rings swell~\cite{lamura2024,locatelli2021} and long ones collapse~\cite{locatelli2021}. We avoid this regime.

The driven contour of a segment begins and ends at its two junctions, on rings and open chains alike (Movie~S2). In the sliding coordinate the segment covers $v_0 t < \tilde s < b + v_0 t$. Its leading end advances at the rate $v_0$ beyond the existing contour, so new contour has to be made at the leading junction, and as much is left behind at the trailing one (Movie~S3).

What becomes of the new contour depends on how the leading junction moves. A free leading end advances with the beads and lays the contour out ahead of the chain, as in a fully driven chain~\cite{bianco2018,iseleholder2015}. By contrast, $40$ passive beads ahead drift some fifty times more slowly than the driven beads slide (Sec.~S2). Because the junction then does not advance with the beads, new contour is extruded beside the old (Movie~S4). We call the junction held when lengthening the passive polymer ahead no longer changes the size of the segment. A held junction still wanders, and the contour gathers around its path, where the segment has most contacts [Fig.~\ref{fig:ends}(b)]. When the first passive bead is fixed in space, the junction is pinned. The contour then gathers around one point, which makes the segment a third smaller than a held one.

If contour is made at the junction, every stretch of it has an age. Contour that emerged a time $a/v_0$ ago lies $a$ beads behind the leading junction [Fig.~\ref{fig:test}(a)]. We define the age function $\Phi(a)$ as the size of the $a$ youngest beads, with $\Phi(b) = \RAs$. A stretch of $a$ beads is extruded in the time $a/v_0$ and relaxes in its Rouse time, which grows faster with $a$. Every stretch longer than a length set by the rate, $7$ to $16$ beads in our simulations, is extruded faster than it relaxes (Sec.~S5). The age function should then depend on how the leading junction moves, and not on the segment's length or the passive polymer behind it.

The measured age functions group by what holds the leading junction [Fig.~\ref{fig:test}(b)]. Held segments nearly share one age function at all lengths shown, whether between two tails, with a single tail ahead or on a ring. When the only tail lies behind, the segment instead leads the chain and has the age function of a fully driven chain. There the size of a stretch is known to depend only on its distance from the leading end~\cite{tejedor2024}, which is its age. About ten passive beads ahead, or a loop of twice as many on a ring, suffice to hold the junction (Sec.~S3). With fewer it is no longer held, which helps the whole polymer grow again as $x$ approaches $1$ [Fig.~\ref{fig:object}(b)].

If the drive enters only as the rate at which contour is made, an undriven chain should build the same segment when fed at that rate from a point that moves like the leading junction. To test this we feed an undriven chain of the same model, bead by bead, through a nozzle at the measured rate $v_0$ [Fig.~\ref{fig:test}(a)]. The nozzle of this fed chain stands for the leading junction and is either held by a passive tail or fixed in space. The chain's oldest bead is removed as each new one enters, so that it keeps $b$ beads.

With a passive tail holding the nozzle, the fed chain builds a segment like the held one [Fig.~\ref{fig:test}(b), Movie~S5]. Both sizes grow as $b^{\,p}$ with $p\simeq0.74$, though the fed chain's age function lies slightly below the segment's (Sec.~S6). Fixing the nozzle, like pinning the leading junction of the driven segment, reduces the size by about a third.

With inertia and fluctuating bonds the mapping is approximate. The tension inside the segment then exceeds its passive value [Fig.~\ref{fig:ends}(c)]. Without inertia this excess nearly disappears, yet the held segment remains compact, with $p\simeq0.75$. Its size falls with the rate about as fast as that of the fed chain with a fixed nozzle (Secs.~S4 and S6). Even then the measured $v_0$ exceeds $f/(\gamma\ell)$ by a fifth, mostly because the tangent cuts the corner between two bonds.

In the fed chain, repulsion spreads the contour against the friction of the beads. With a fixed nozzle, removing nonbonded repulsion lowers $p$ to $0.55$ (Sec.~S6). For an ideal chain fed through a fixed nozzle, Rouse motion makes a bead's mean squared distance from the nozzle grow as the square root of its age, giving $p=1/2$ in the long-chain limit~\cite{starkov2021}.

For a mean-field estimate of the fed chain's size we retain only the isotropic excess osmotic pressure $\Pi_{\rm ex}(\rho)$ of a semidilute solution of undriven chains at bead density $\rho$~\cite{sakaue2009} and omit the stress carried by the chain. The density obeys the porous-medium equation~\cite{vazquez2007,moriel2026} $\partial_t \rho = \gamma^{-1}\,\nabla^2 \Pi_{\rm ex}(\rho) + v_0\,\delta(\bm r - \bm r_{\mathrm s})$ with a source at the junction $\bm r_{\mathrm s}$. Contour is removed at age $b$. For a source at rest we take the chain to form a spherical pile of radius $R$, with the oldest contour at its sharp edge. In steady flow $v_0$ beads cross each concentric sphere per unit time, so that $\Pi_{\rm ex}\sim\gamma v_0/R$ at a mean density of order $b/R^3$. As the feed rate rises, an incompressible pile keeps its size, with the globule's $p=2/3$, whereas a compressible pile shrinks under the higher pressure. At fixed rate the pressure falls as the pile expands, so a compressible pile becomes less dense and grows faster with length than a globule. For $\Pi_{\rm ex}=K\rho^m$, with $m\to\infty$ in the incompressible limit, the steady solution gives
\begin{equation}
  \RAs = C_m \left(\frac{K}{\gamma v_0}\right)^{\!\alpha} b^{\,p}, \quad p = \frac{2m}{3m-1}, \quad \alpha = \frac{2}{3m-1} ,
  \label{eq:exponents}
\end{equation}
where $C_m$ depends on $m$ alone. We determine $K$ and $m=2.58$ from the pressure of undriven chains at the mean densities of held segments and extrapolate this law into the dense centre of the pile (Secs.~S7.1 and S7.2).

\begin{figure}[!tb]
  \includegraphics[width=\columnwidth]{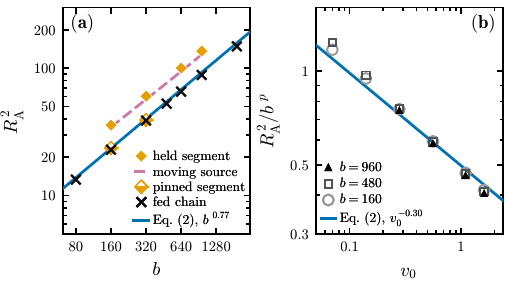}
  \caption{\label{fig:closure}Sizes of segments and of the fed chain compared with the mean-field estimate. The fed chain has a fixed nozzle; solid lines give Eq.~(\ref{eq:exponents}), for a source at rest. (a) Size $\RAs$, in $\sigma^2$, against length $b$ for held and pinned segments at $f=2$ and for the fed chain at the held segment's sliding rate. The dashed line gives the estimate for a source moving along the recorded path of the held junction. (b) Size of the fed chain divided by $b^{\,p}$, with the $p$ of Eq.~(\ref{eq:exponents}), against the feed rate $v_0$, in beads per unit time.}
\end{figure}

Equation~(\ref{eq:exponents}) has no adjustable parameter, but it is sensitive to the stress carried by the chain and to how the oldest contour is removed (Sec.~S7.5). It applies to a source at rest, here a fixed nozzle or a pinned junction. It slightly overestimates the size of the fed chain with a fixed nozzle and gives $p=0.77$ against the measured $0.75$ to $0.76$ [Fig.~\ref{fig:closure}(a)]. For $320$ beads fed at the held segment's sliding rate at $f=2$ it gives $40\,\sigma^2$, against $39\,\sigma^2$ for both the fed chain and the pinned segment. Moving the source along the recorded path of the held junction raises the estimate to $57\,\sigma^2$, against $60\,\sigma^2$ for the held segment (Sec.~S7.3). The junction's motion thus accounts for most of the increase in size from the pinned to the held segment.

However, the fed chain with a fixed nozzle shrinks faster with increasing feed rate than the estimate predicts [Fig.~\ref{fig:closure}(b)]. The fitted exponent $\alpha$ is $0.33$ to $0.35$ at the three lengths, against $0.30$ from Eq.~(\ref{eq:exponents}). For a source at rest, balancing isotropic pressure against drag requires $\alpha=3p-2$ at every length and rate, whatever the pressure law. Over the three highest rates the measured $\alpha$ exceeds $3p-2$, also with almost no inertia (Secs.~S6 and S7.4). This balance therefore cannot give both exponents.

In summary, a tangential drive compacts a segment that nothing rigid stops, on a ring as on an open chain, because the passive polymer ahead of it keeps its leading junction from advancing with the beads. Its contour is then extruded at this junction faster than it relaxes, like a chain from a nozzle. Indeed, an undriven chain fed at the sliding rate through a nozzle builds much the same segment. The picture assumes an overdamped, inextensible chain and is tested at one bending stiffness for P\'eclet numbers up to $3$. Once the junction's path is known, the osmotic pressure of the fed chain gives an estimate of the held segment's size, but with a fixed nozzle this chain shrinks faster with increasing feed rate than the estimate predicts. A prediction needs a law for the junction's motion and an account of the stress carried by the chain.

The dense domain of a held segment [Fig.~\ref{fig:ends}(a)] resembles the contact domains of chromatin~\cite{dixon2012,nora2012}, which loop extrusion can produce~\cite{sanborn2015,fudenberg2016}. Like a loop extruded from one side~\cite{ganji2018,banigan2020}, a held segment is extruded at one junction, but nothing ties its two junctions together. A stripe like that of Fig.~\ref{fig:ends}(a) appears with extrusion from one side~\cite{banigan2020} and with a nonreciprocal attraction between two loci~\cite{goychuk2026}.

Fed at a constant rate from a fixed point, a free-draining chain should be compact like our fed chain, with an exponent near $0.75$. In our picture the chain pinned at its leading end~\cite{wu2025} is such a chain, fed at its own sliding rate. With hydrodynamic interactions we expect another exponent~\cite{vansteijn2024}. Chains driven through a pore faster than they relax are compressed on the far side~\cite{lehtola2009,bhattacharya2010,saito2013,moisio2016}, but there the force is constant, the feed slows, and the exponent is larger~\cite{bhattacharya2010}. Feeding a chain through a pore at a constant rate would test the compaction experimentally.

\begin{acknowledgments}
We thank Andriy Goychuk, Mohammad Reza Ejtehadi, Zeynab Ayoubi, Sara Iranbakhsh and Yasamin Modabber for discussions.
\end{acknowledgments}

\bibliography{refs-arxiv}

\end{document}


\title{Supplemental Material:\\
Tangentially driven polymer segment as a passive extruded chain}

\author{Ehsan Irani}
\email[Contact author: ]{ehsan.irani@helmholtz-hzi.de}
\affiliation{Department of Systems Immunology, Helmholtz Centre for Infection Research, Braunschweig, Germany}

\date{\today}

\maketitle

\section{Model and protocol}
\label{sec:protocol}
\subsection{Forces and dynamics}
We use the symbols and units of the Letter, with $\sigma=M=\kT=1$. All beads repel each other through the WCA potential
\begin{equation}
 U_{\WCA}(r)=4\epsilon\left[\left(\frac{\sigma}{r}\right)^{12}-\left(\frac{\sigma}{r}\right)^{6}\right]+\epsilon
 \quad\text{for } r<r_c=2^{1/6}\sigma,
 \label{eq:wca}
\end{equation}
and zero beyond, with $\epsilon=\kT$. We cap its force at $100\,\kT/\sigma$, a value it reaches only
below $r\approx0.92\,\sigma$. Only the solutions of passive chains (Sec.~\ref{sec:pressure}) run
without the cap. Neighbours along the backbone are bonded by the FENE potential~\cite{kremer1990}
\begin{equation}
 U_{\rm FENE}(r)=-\frac{kR_0^2}{2}\ln\!\left[1-\left(\frac{r}{R_0}\right)^{2}\right],
 \label{eq:fene}
\end{equation}
with $k=30\,\kT/\sigma^2$ and $R_0=1.6\,\sigma$. Bonded pairs are not excluded from the WCA repulsion,
and each bond carries a WCA term of its own, so that a bonded pair feels the repulsion twice. The FENE attraction balances this doubled repulsion at
$\ell_0=0.999\,\sigma$, slightly below the mean bond length $\ell=1.01\,\sigma$. Two successive
bonds, with unit vectors $\hat{\bm u}_{i-1}$ and $\hat{\bm u}_i$, also carry the bending energy
\begin{equation}
 U_{\rm bend}=\kappa_\theta\,(1-\hat{\bm u}_{i-1}\cdot\hat{\bm u}_i),
 \label{eq:bend}
\end{equation}
with $\kappa_\theta=\kT$.

The drive of the Letter acts only on beads with two neighbours~\cite{bianco2018}, so the two end
beads of an open chain stay passive. The beads follow underdamped Langevin dynamics with the friction
coefficient $\gamma=2$, without hydrodynamic interactions. In the runs without inertia we integrate
the overdamped equations instead, with the Leimkuhler--Matthews method~\cite{leimkuhler2013} for
driven polymers and the Euler--Maruyama method for the fed chain.

\begin{table}[!htbp]
\caption{\label{tab:params}Time steps, preparation and sampling, with times in units of $\sigma\sqrt{M/\kT}$. The rings and
open chains of the first two rows relax without drive for $n=\max(10^6,32N^2)$ steps.}
\centering\small
\begin{tabular}{@{}lll@{}}
\toprule
System & $\Delta t$ & Preparation and sampling \\
\midrule
Rings & $0.01$ & Last half of $2n$ driven steps ($4n$ if fully driven) \\
Open chains, Fig.~1(c) fit & $0.01$ & Last half of about $9n$--$13n$ driven steps \\
Pinned segments, $b=160$ & $0.01$ & Relax $2\times10^4$, settle under drive $10^4$, sample $87\,400$ time units \\
Pinned segments, $b=320$ & $0.01$ & Relax $6\times10^4$, settle under drive $2\times10^4$, sample $10^5$ time units \\
Driven polymers, no inertia & $10^{-3}$ & Discard about $40b/v_0$ time units on open chains, $5000$ on rings \\
Fed chain, mass $M$ or $M/16$ & $0.01$ or $0.00125$ & Discard $2b/v_0$ time units, including filling \\
Fed chain, no inertia & $0.00025$ & Discard $2b/v_0$ time units, including filling \\
Solutions & $0.01$ & Sample $1.4\times10^6$ steps after $6\times10^5$ to equilibrate \\
\bottomrule
\end{tabular}
\end{table}

\subsection{Preparation and feeding}
The driven rings and open chains start from random Fourier curves of minimised
energy, with knotted rings redrawn. Each polymer then relaxes without drive
(Table~\ref{tab:params}). Passive references are the same polymers at $f=0$. The open chains of
the fit in Fig.~1(c) of the Letter carry two $40$-bead tails. A segment with a single tail in
Fig.~3 of the Letter has one passive bead at its other end. Runs without inertia restart from
stored frames of runs with inertia. For a pinned segment we grow a self-avoiding chain and fix the first passive
bead ahead of the segment.

The fed chain receives one undriven bead every $1/v_0$ time units. Once it holds $b$ beads, the
oldest bead is removed at each addition. Only the fed beads count in $b$, which runs from $80$ to
$1920$. We feed at the three sliding rates measured in Sec.~\ref{sec:corrections}, called the
matched rates below; the chain with a fixed nozzle is also fed more slowly. Each new bead is placed at the
distance $\ell_0$ from its neighbour, so that its bond starts at zero force.

\paragraph{Held nozzle.} The run starts from a straight line of two fed beads and a $40$-bead tail.
The tail is attached by a free hinge that slides uniformly along the youngest bond in the time
$1/v_0$. When the hinge reaches the youngest bead, a new bead is placed at the distance $\ell_0$ from it,
with the velocity of the youngest bead. The direction $\hat{\bm u}$ of the new bond is drawn from the Boltzmann distribution of its
bending energy, Eq.~(\ref{eq:bend}),
\begin{equation}
 P(\hat{\bm u})\propto\exp(\kappa_\theta\,\hat{\bm u}_{\rm p}\cdot\hat{\bm u}),
\end{equation}
where $\hat{\bm u}_{\rm p}$ is the direction of the preceding bond. The direction is drawn again while a bead other than the youngest lies within
$r_c$ of the new bead.

\paragraph{Fixed nozzle.} The chain starts empty. A prescribed row of four beads with spacing $\ell_0$ moves
towards the nozzle at the speed $v_0\ell_0$. At the nozzle the first bead of the row joins the chain,
and a new bead is appended to the end of the row. In runs with inertia the bead that joins the
chain keeps the feed velocity, to which a thermal velocity is added.

\paragraph{Solutions of passive chains.} A periodic cube holds $3200$ passive beads in chains of $400$
or $800$, at seven densities from $0.05$ to $0.15$. We sample the molecular virial every $200$
steps.

\subsection{Averages and codes}
Each data point is the mean of $2$ to $168$ independent run averages, given with its standard error
unless stated otherwise. Only the solutions at the highest density rest on two runs. Driven
polymers are simulated with our Rust code, fed chains and pinned segments with our Julia code.
Both use the force field of Eqs.~(\ref{eq:wca})--(\ref{eq:bend}), and on held segments they agree
in the segment size $\RAs$ to within $0.5\,\%$. Our earlier simulations~\cite{ayoubi2026} used Molly.jl~\cite{greener2024}.

\section{Contacts and forces at the junctions}
\label{sec:contacts}
At its two junctions a held segment pulls the passive polymer behind it and pushes the one ahead,
while the bond tension inside it stays flat.

\begin{figure}[!htbp]
\centering
\includegraphics[width=6.0in]{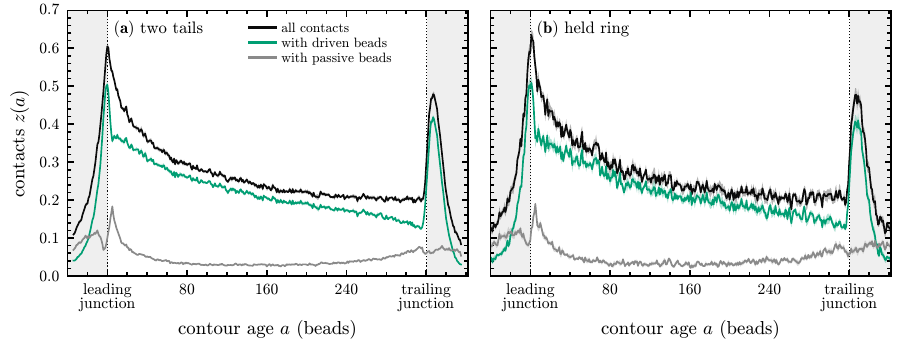}
\caption{\label{fig:contacts}Contacts per bead $z(a)=\sum_jC_{ij}$ of the bead $i$ at contour age $a$,
split by partner, in held segments of $b=320$ at $f=2$: all contacts (black), those with driven
beads (green) and those with passive beads (grey). (a) Open chain of $N=400$ with two $40$-bead
tails. (b) Held ring of $N=400$. As in Fig.~2 of the Letter, $C_{ij}$ is the probability that two
beads at least five apart along the contour lie closer than $1.5\,\sigma$. The age $a$ runs from
the leading junction to the trailing one, opposite to $s/b$ in Fig.~2(b) of the Letter. Shading
marks the passive polymer, and five beads at each chain end are not shown. Bands give standard
errors.}
\end{figure}

\paragraph{Contact partners.}
The passive polymer just behind the segment touches mainly driven beads, and these contacts
make the stripe and the peak behind the trailing junction in Fig.~2(a,b) of the Letter.
In both polymers of that figure the passive bead five beads behind the trailing junction has
$86\,\%$ of its contacts with driven beads. Longer segments show the same pattern
(Fig.~\ref{fig:contacts}): just behind the trailing junction the contacts rise to a peak, and
most of them are with driven beads, on the open chain as on the ring.

\paragraph{Bond tension.}
If the drive pressed the segment against the polymer ahead, each bead would pass its push on to
the next, and the bond tension $\tau$ would change by about $f$ from one bond to the next. Instead, the
tension is flat. Here $\tau$ is the mean FENE attraction of a bond less both its WCA
repulsions. Leaving out $40$ bonds next to each junction, a straight-line fit of the tension
inside the segment has a slope below $0.002f$ per bond in magnitude, on rings and open chains at
three lengths. At the junctions the tension differs from that in the interior, and we compare it with the tension of an isolated bond in equilibrium under no load.
Its length $r$ is distributed as $P(r)\propto r^2e^{-U(r)/\kT}$, where $U$ is the potential of the
bond and $r^2$ counts the orientations of a bond of length $r$. Integrating by parts gives the mean force
\begin{equation}
 \tau_0=\langle U'(r)\rangle=2\kT\Big\langle\frac{1}{r}\Big\rangle=1.99\,\kT/\sigma.
\end{equation}
In Fig.~2(c) of the Letter the trailing junction bond reads far above this level and the leading
one below it, on the ring as on the open chain.

\paragraph{Push at the leading junction.}
The segment pushes the passive polymer ahead along the junction bond, with a force of the order
of a single bead's drive. On open chains at $f=2$, pooled over two lengths and over $40$ and $79$
passive beads ahead, the momentum balance of that polymer, projected on the junction bond, gives
a push of $0.80f$ beyond the level $\tau_0$.

\paragraph{Drift of the polymer ahead.}
Under this push the passive polymer ahead moves far more slowly than the beads slide. Its drift along
the junction bond is the drag on it, taken from its momentum balance, divided by its friction
$\gamma L_{\rm lead}$, where $L_{\rm lead}$ is its number of beads. For $L_{\rm lead}=40$ the drift
is about $2\,\%$ of the speed $v_0\ell$ at which the beads slide, so that the junction hardly
advances while the beads arrive.

\section{How much passive polymer holds a segment, and the exponents}
\label{sec:holding}
\begin{figure}[!htbp]
\centering
\includegraphics[width=4.4in]{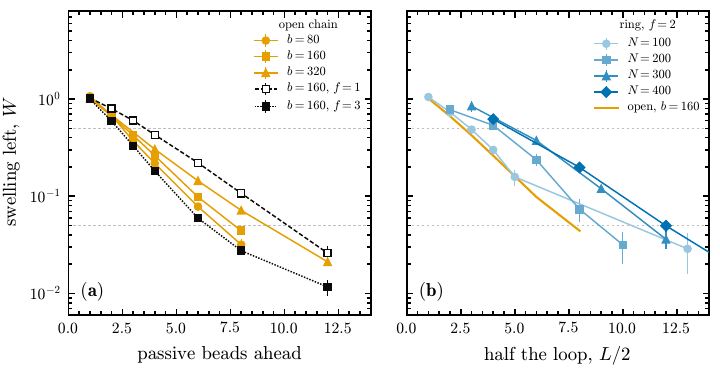}
\caption{\label{fig:holding}Swelling left, $W$, against the length of the passive polymer ahead.
(a) Open chains against the number of passive beads ahead: $b=80$, $160$ and $320$ at $f=2$
(orange) and $b=160$ at $f=1$ and $3$ (black). (b) Rings at $f=2$ against half the loop length,
$L/2$; the orange line repeats the open chain with $b=160$. Grey lines mark $W=0.5$ and $0.05$.
Bars give approximate standard errors. All points enter the interpolation; only those above twice
their error are plotted.}
\end{figure}

About ten passive beads ahead suffice to hold the leading junction of an open chain at $f=2$, and
a ring needs a loop of roughly twice that length (Fig.~\ref{fig:holding}). As in the Letter, a
junction is held when lengthening the passive polymer ahead no longer changes the size of the
segment. With less passive polymer ahead the segment swells, up to the size $F$ of a fully driven
polymer. We measure the fraction of this swelling that is left by
\begin{equation}
 W=\frac{\RAs-H}{F-H},
\end{equation}
where $H$ is the size of the held segment. Thus $W=1$ for a fully driven polymer and $W=0$ for a
held segment, and we quote the length of the passive polymer ahead at which $W$ has fallen to $0.05$.

\paragraph{Open chains.}
We keep $b$ fixed and divide $80$ passive beads between the two tails, with $1$ to $20$ of them
ahead of the segment. Here $H$ is the size with equal tails, and $F$ is that of the fully driven
chain, whose only passive beads are its two ends. With a single bead ahead $W$ is still close
to $1$, and it falls steeply as beads are added [Fig.~\ref{fig:holding}(a)]. Interpolating
$\ln W$ linearly between the simulated tail lengths, we find $W=0.05$ at $7$ to $9$ beads ahead
for $b=80$ to $320$. Fewer beads suffice at a stronger drive.

\paragraph{Rings.}
On a ring the passive polymer ahead of the segment is the loop, which also lies behind it. We
vary its length $L$ at fixed $N$, so that the segment lengthens as the loop shortens, $b=N-L$.
The size $H$ of the held segment at each $b$ therefore comes from rings with long loops, through
a quadratic fit of $\ln\RAs$ against $\ln b$ on rings with $L\ge80$ and $b\ge40$, weighted by
the inverse variance of $\ln\RAs$. The size $F$ is that of the fully driven ring of the same $N$. At $f=2$,
$W$ falls to $0.05$ at $L=15$ to $24$ for $N=100$ to $400$, about twice the number of beads
needed ahead on an open chain [Fig.~\ref{fig:holding}(b)].

\paragraph{Pinned junction.}
A held junction still wanders, whereas a pinned one stays at one point. To pin the junction we
fix the first passive bead ahead of a segment between two $40$-bead tails. At $f=2$ and $b=160$
or $320$ this makes $\RAs$ about $35\,\%$ smaller than that of the held segment, which the
Letter quotes as a third.

\paragraph{Exponents.}
Once the junction is held, the exponent $p$ of $\RAs\propto b^{\,p}$ hardly changes with the
length of the passive tails, the force or inertia (Table~\ref{tab:exponents}). The size itself
depends on the force, and Fig.~1(c) of the Letter rescales it by the factor $(f/f_0)^{0.30}$.
The exponent $0.30$ comes from one unweighted least-squares fit of $\ln\RAs$ against $\ln b$ and
$\ln f$ to the mean sizes of segments on rings at $f=1$, $2$ and $3$, with $b=80$ to $450$ and
loops of at least $30$ beads. This exponent is taken against the force, whereas $\alpha$ in
Table~\ref{tab:exponents} is taken against the sliding rate, which grows as $f^{0.96}$ between
$f=1$ and $3$.

\begin{table}[!htbp]
\caption{\label{tab:exponents}Exponents of the size, $\RAs\propto b^{\,p}v_0^{-\alpha}$. Unless
stated, held segments are driven at $f=2$ between two $40$-bead tails, and fed chains are fed at
the matched rate $v_0=1.101$. The exponent $p$ is the slope of a straight-line fit of $\ln\RAs$
against $\ln b$ over the lengths given. The fit is weighted by the inverse variance of
$\ln\RAs$ for the line of Fig.~1(c) of the Letter and for the held segment without inertia, and
unweighted otherwise; with two lengths $p$ is the slope between them. Where a row names two
cases, its two values follow in the same order. ``No repulsion'' omits the repulsion between
nonbonded beads. The exponent $\alpha=-\Delta\ln\RAs/\Delta\ln v_0$ is taken at $b=160$ between
the rates at $f=1$ and $3$. These are the matched rates $v_0=0.561$ and $1.616$, except for the
held segment without inertia, which slides at its own rates, $0.593$ and $1.781$
(Sec.~\ref{sec:corrections}).}
\centering\small
\begin{tabular}{@{}llll@{\hspace{2.5em}}llll@{}}
\toprule
System & $b$ & $p$ & $\alpha$ & System & $b$ & $p$ & $\alpha$ \\
\midrule
\multicolumn{4}{@{}l}{Held segment, two equal tails} & \multicolumn{4}{l}{Fed chain} \\
\quad Mass $M$, line of Fig.~1(c) & $160$--$960$ & $0.742$ & $0.310$ &
\quad Held nozzle & $160$--$640$ & $0.740$ & \\
\quad Mass $M$, $f=1$ to $3$ & $160$--$480$ & $0.741$--$0.750$ & &
\quad Fixed nozzle & $160$--$640$ & $0.757$ & $0.340$ \\
\quad Tails of $40$, $79$ beads & $160$--$320$ & $0.739$, $0.743$ & &
\quad Fixed nozzle & $480$--$1920$ & $0.746$ & \\
\quad Without inertia & $160$--$640$ & $0.748$ & $0.329$ &
\quad Fixed nozzle, mass $M/16$ & $160$--$640$ & $0.751$ & $0.341$ \\
\multicolumn{4}{@{}l}{Mean-field estimate, Eq.~(2) of the Letter} &
\quad Fixed nozzle, without inertia & & & $0.334$ \\
\quad Implied exponents & & $0.766$ & $0.297$ &
\quad Fixed nozzle, no repulsion & $160$--$640$ & $0.551$ & \\
\bottomrule
\end{tabular}
\end{table}

\section{Sliding rate and the effect of inertia}
\label{sec:corrections}
In the continuum limit of an overdamped chain with fixed bond length, the beads slide at the
rate $f/(\gamma\ell)$ and the contour evolves as a passive chain. With inertia, discrete beads
and fluctuating bonds the mapping is approximate, and runs without inertia show which
deviations are due to inertia. Without inertia the beads still slide a fifth faster than
$f/(\gamma\ell)$ and the held segment remains compact, whereas the excess size of fully driven
rings and the excess tension nearly disappear.

\paragraph{Sliding rate.}
Because the fed chain is fed at the sliding rate, we measure $v_0$ and do not take it from the
force. A bead that slides at the rate $v_0$ advances along the contour by $v_0$ beads per unit
time. At bead $i$, with position $\bm r_i$, we take the step from one bead to the next along
the contour to be the centred difference
\begin{align}
 \bm d_i&=\frac{\bm r_{i+1}-\bm r_{i-1}}{2},
\intertext{so that sliding gives the bead the velocity $v_0\bm d_i$. From the bead velocities
$\bm v_i$ we therefore estimate the rate as}
 v_0&=\Big\langle\frac{\bm v_i\cdot\bm d_i}{|\bm d_i|^2}\Big\rangle,
 \label{eq:rate}
\end{align}
averaged over time and over all driven beads except the first and the last. On a $200$-bead ring
with $b=160$ this gives $v_0=0.561$, $1.101$ and $1.616$ at $f=1$, $2$ and $3$, all above
$f/(\gamma\ell)$. These are the matched rates at which we feed the fed chain.

\paragraph{Rate without inertia.}
Even without inertia the beads slide faster than $f/(\gamma\ell)$. A bead then has no defined
velocity, so we replace $\bm v_i$ in Eq.~(\ref{eq:rate}) by the deterministic force on the bead
divided by $\gamma$. On held segments, omitting ten beads at each junction, this gives
$1.20f/(\gamma\ell)$ at all three forces. Most of the excess arises because the tangent cuts the
corner between two bonds. The drive moves a bead by $f/\gamma$ per unit time along the tangent,
whereas the step along the contour has the length $|\bm d_i|$, which at a corner is shorter
than a bond. The drive alone thus gives the rate $f/(\gamma|\bm d_i|)$. For two bonds of length
$\ell$ with the mean cosine $\langle\hat{\bm u}_{i-1}\cdot\hat{\bm u}_i\rangle=0.47$ between
them, this rate exceeds $f/(\gamma\ell)$ by the factor
\begin{equation}
 \frac{\ell}{|\bm d_i|}\simeq\sqrt{\frac{2}{1+0.47}}=1.17.
\end{equation}

\paragraph{Held segments without inertia.}
Without inertia the held segment remains compact. Its size depends on the length and on the rate
much as with inertia, with both exponents slightly larger (Table~\ref{tab:exponents}). Its
exponent $\alpha$ is then close to that of the fed chain with a fixed nozzle
(Sec.~\ref{sec:toy}).

\paragraph{Fully driven rings.}
The mapping predicts that a fully driven ring keeps its passive size, yet with inertia our rings
are up to a tenth larger. Without inertia they nearly keep the passive size. At $f=2$ and without inertia the ring of $100$ beads has $1.01$ times the size of the passive ring, against $1.08$ with
inertia [Fig.~1(b) of the Letter]. As a measure of inertia we take the distance $fM/\gamma^2$
that a bead moving at $f/\gamma$ travels within the time $M/\gamma$. For rings of $200$ beads we
made it four and sixteen times shorter, by a higher friction, a lighter bead or both. The size
is the same in both cases, $0.99$ times the passive size against $1.10$ at the inertia of the
Letter, so we take these rings to be in the overdamped limit. Standard errors are at most
$0.02$.

In two dimensions, overdamped flexible self-avoiding rings do swell with the
drive~\cite{lamura2024,lamura2026}, by an amount set approximately by the product of $N$ and the
P\'eclet number $f\sigma/\kT$~\cite{lamura2026}. The near-passive size of our rings at $f=2$
therefore need not hold for longer rings or a stronger drive. The drive of those simulations
also differs from ours. It points along the chord between the two neighbours of a bead and
weakens where the ring bends, whereas ours has a constant magnitude.

\paragraph{Tension.}
With inertia the tension inside the segment of Fig.~2 of the Letter exceeds that of a bond
inside a passive chain by $37\,\%$. Without inertia the tension inside held segments instead
lies $1$ to $5\,\%$ below that of the passive ring, also without inertia and at the same time
step. We compare at the same time step because the step of the runs without inertia biases the bond forces. The size is hardly affected, because at $b=160$ and $f=3$ halving the step changes the
mean $\RAs$ by less than $1\,\%$.

\section{Extrusion and relaxation}
\label{sec:age}
Every stretch of contour longer than $7$ to $16$ beads, depending on the matched rate, is extruded
faster than it relaxes. Extruding a stretch of $a$ beads takes the time $a/v_0$, whereas the
stretch relaxes in about its Rouse time,
\begin{equation}
 t_{\rm R}(a)=\frac{\gamma a\langle R_{\rm ee}^2(a)\rangle}{3\pi^2\kT},
 \label{eq:rouse}
\end{equation}
where $\langle R_{\rm ee}^2(a)\rangle$ is the mean squared end-to-end distance of a passive stretch
of $a$ beads. For such stretches our passive polymers give
\begin{equation}
 \langle R_{\rm ee}^2(a)\rangle\simeq6.8\,\langle R_{\rm g}^2(a)\rangle,\qquad
 \langle R_{\rm g}^2(a)\rangle\simeq0.262\,a^{2\nu},
\end{equation}
where $R_{\rm g}(a)$ is the gyration radius of the stretch and $2\nu=1.21$ is the exponent with
which the squared gyration radius of passive rings grows with their number of beads, close to that
of passive open chains. With these sizes the Rouse time grows faster with $a$ than the time of
extrusion,
\begin{align}
 t_{\rm R}(a)&=t_1a^{1+2\nu},\qquad t_1=\frac{6.8\times0.262\,\gamma}{3\pi^2\kT}=0.12,
\intertext{and the two times are equal at the length}
 a^*&=(v_0t_1)^{-1/(2\nu)},
\end{align}
beyond which a stretch is extruded faster than it relaxes.

Equation~(\ref{eq:rouse}) fixes the relaxation time only up to a numerical factor. The mean
squared end-to-end distance of a stretch relaxes in half its Rouse time, whereas the stretch needs
the time
\begin{equation}
 \frac{\langle R_{\rm ee}^2(a)\rangle}{6D}=\frac{\pi^2}{2}\,t_{\rm R}(a)
\end{equation}
to diffuse over its own size, where $D=\kT/(\gamma a)$ is the diffusion coefficient of a free chain
of $a$ beads. These two times amount to $t_1=0.06$ and $t_1=0.6$, and we vary $t_1$ between them.
Because the shortest relaxation time gives the largest $a^*$, we quote $a^*$ for $t_1=0.06$. For
the sliding rates of Sec.~\ref{sec:corrections} this gives $16$, $9$ and $7$ beads at $f=1$, $2$
and $3$.

\section{The fed chain}
\label{sec:toy}
If the drive enters only as the rate at which contour is made, an undriven chain fed at that
rate from a point that moves like the leading junction should build the same segment. Fed
through a held nozzle, it builds much the same one.

\paragraph{Held nozzle.}
With a held nozzle the fed chain and the held segment have nearly the same $p$
(Table~\ref{tab:exponents}), but the fed chain is slightly smaller. Its age function $\Phi(a)$,
the size of its $a$ youngest beads, lies $3$ to $6\,\%$ below that of a held segment of the same
length, from $a=20$ up to the whole chain, $a=b$. The comparison uses the fed chains of Fig.~3(b) of the Letter, with $b=320$ and $640$ at the matched rate of $f=2$.

\paragraph{Fixed nozzle.}
The fed chain with a fixed nozzle is the one to which the estimate of Sec.~\ref{sec:eos} applies.
At the matched rate of $f=2$ and at $b=160$, $320$ and $640$ its size $\RAs$ is about $33\,\%$
smaller than with a held nozzle. Its exponent $p$ is slightly larger than the held segment's over
$b=160$--$640$ and falls at longer lengths (Table~\ref{tab:exponents}).

\paragraph{Feed rate.}
With a fixed nozzle the size falls with the feed rate as $v_0^{-\alpha}$. Unweighted
straight-line fits of $\ln\RAs$ against $\ln v_0$ over the rates of Fig.~4(b) of the Letter give
$\alpha=0.33$ to $0.35$ at the three lengths of that panel, $b=160$, $480$ and $960$. Taken between the slowest and the fastest matched rate at $b=160$, $\alpha$ changes by less than $0.01$ with beads
$16$ times lighter or without inertia (Table~\ref{tab:exponents}). The value without inertia is less certain than the other two, because the mean size of these runs at the slowest matched rate is $1.3\,\%$ larger in the second half of the sampling interval than in the first. An increase of this magnitude at the slow
end of the rate interval raises $\alpha$ by about $0.01$. The held segment without inertia has a
similar $\alpha$ (Table~\ref{tab:exponents}, Sec.~\ref{sec:corrections}).
Section~\ref{sec:rate} tests the exponents of the fed chain against the relation $\alpha=3p-2$.

\paragraph{Without repulsion.}
Repulsion between nonbonded beads spreads the fed chain. To show this, we feed a chain through a
fixed nozzle at the matched rate of $f=2$, with inertia, and remove only the WCA repulsion
between nonbonded beads. Bonded pairs keep their doubled repulsion, and the bending energy
stays. The chain then has $0.41$ of its size with repulsion at $b=160$ and $0.31$ at $b=640$.
Its exponent $p$ falls to $0.55$ (Table~\ref{tab:exponents}), towards the value $1/2$ for a
long ideal chain extruded faster than it relaxes~\cite{starkov2021,chan2024}.

\section{Mean-field estimate}
\label{sec:eos}
Equation~(2) of the Letter estimates the size of the fed chain by balancing the excess osmotic
pressure of passive chains, which spreads the fed beads, against their drag. The pressure is
measured on solutions of passive chains, so that no parameter is fitted to the fed chain. The
balance omits the stress carried by the chain and removes the oldest contour at a sharp edge, and
the size it gives is sensitive to both simplifications (Sec.~\ref{sec:stress}). For a fixed nozzle
Eq.~(2) slightly overestimates the size of the fed chain and the exponent $p$, whereas it
underestimates how fast the size falls with the feed rate (Sec.~\ref{sec:rate}).

\subsection{Pressure of the passive solutions}
\label{sec:pressure}
\begin{figure}[!htbp]
\centering
\includegraphics[width=3.0in]{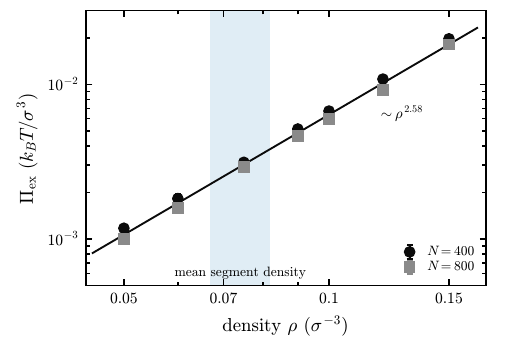}
\caption{\label{fig:eos}Excess pressure of the passive solutions against density,
for chains of $N=400$ (circles) and $800$ (squares). The line has slope $2.58$.
Shading spans the mean densities of held segments at $f=2$. Standard errors are smaller than
the symbols.}
\end{figure}
The pressure law comes from the solutions of Sec.~\ref{sec:protocol}, in which the passive chains
have $N=400$ or $800$ beads. Part of the pressure $\Pi$ of such a solution is the ideal pressure
of the chain centres, which a pile made of a single chain lacks. We subtract it,
\begin{equation}
 \Pi_{\rm ex}=\Pi-\rho\kT/N,
\end{equation}
and fit the excess pressure near the mean densities of held segments by the power law
(Fig.~\ref{fig:eos})
\begin{equation}
 \Pi_{\rm ex}=K\rho^m.
 \label{eq:powerlaw}
\end{equation}

As the mean density of a segment we take that of a uniform sphere with the gyration radius of the segment,
\begin{equation}
 \bar{\rho}=\frac{b}{(4\pi/3)(5\RAs/3)^{3/2}},
\end{equation}
which at $f=2$ falls from $0.082$ to $0.067$ as $b$ rises from $160$ to $960$. We therefore
take $m$ as the slope of $\ln\Pi_{\rm ex}$ against $\ln\rho$ around these densities. Central
differences at $\rho=0.06$, $0.075$ and $0.09$ for both chain lengths, weighted by inverse
variance, give $m=2.58$, and averaging $\Pi_{\rm ex}/\rho^m$ over these points gives $K=2.43$ in
reduced units. The two chain lengths have similar slopes, but the longer chains give about
$10\,\%$ less pressure. Because the size in Eq.~(2) of the Letter depends on $K$ only through the
factor $K^{\alpha}$, using each length separately shifts the estimate by about $1.6\,\%$ either
way.

\subsection{Source at rest}
\label{sec:rest}
For a source at rest the steady pile has a closed form, which gives Eq.~(2) of the Letter. The
equation for the density in the Letter expresses that the drag on the moving beads balances the
pressure gradient, so that the flux of beads is
\begin{equation}
 \bm j=-\frac{\nabla\Pi_{\rm ex}}{\gamma}.
 \label{eq:flux}
\end{equation}
In a steady spherical pile whose oldest contour is removed at a sharp edge, at the radius $R$,
the $v_0$ beads fed per unit time cross every smaller sphere about the source. The pressure
therefore obeys
\begin{equation}
 -4\pi r^2\,\frac{d\Pi_{\rm ex}}{dr}=\gamma v_0,\qquad \Pi_{\rm ex}(R)=0.
\end{equation}
Integrating, and inverting the power law of Eq.~(\ref{eq:powerlaw}), gives the pressure and the
density,
\begin{equation}
 \Pi_{\rm ex}(r)=\frac{\gamma v_0}{4\pi}\Big(\frac{1}{r}-\frac{1}{R}\Big),\qquad
 \rho(r)=\Big[\frac{\Pi_{\rm ex}(r)}{K}\Big]^{1/m}.
\end{equation}
The bead number is the integral of $4\pi r^2\rho$ over the pile, and $b\RAs$ is that of
$4\pi r^4\rho$, so that
\begin{equation}
 b=4\pi c^{1/m}B_3R^{3-1/m},\qquad \RAs=R^2\,\frac{B_5}{B_3},
\end{equation}
with $c=\gamma v_0/(4\pi K)$ and the beta functions $B_n=\mathrm B(n-1/m,1+1/m)$. Eliminating $R$
gives Eq.~(2) of the Letter with the prefactor
\begin{equation}
 C_m=\frac{B_5}{B_3}(4\pi)^{\alpha-p}B_3^{-p},
\end{equation}
which is $0.470$ for $m=2.58$, and with the exponents listed in Table~\ref{tab:exponents}. The
exponents follow already from the scaling argument of the Letter, by dimensional analysis as for a
droplet growing from a source~\cite{moriel2026}, and the closed form adds the prefactor.

Towards the source the density rises as $r^{-1/m}$, so that the dense centre of the pile lies
above the densities at which we measured the pressure. At the matched rate of $f=2$ the estimate
places $34\,\%$ of the beads above the highest measured density, $0.15$, at $b=160$ and $15\,\%$
at $b=960$, and for these beads it extrapolates the pressure law.

\subsection{Moving source}
\label{sec:moving}
A held junction wanders, and the contour gathers around its path. To estimate the size of a held
segment, we therefore move the source along recorded paths of its leading junction. On these
paths the estimate lies $3.5$ to $6\,\%$ below the size of the held segment, with $57$ against
$60\,\sigma^2$ at $b=320$.

The paths are trajectories of the last driven bead in the laboratory frame, for segments driven
at $f=2$ between two $40$-bead tails. We take $128$ of them at each of four lengths from $b=160$
to $960$.
Along each path we represent the density by parcels of equal bead number. The source emits $1200$ of them at equal
intervals in the time $b/v_0$, with $v_0$ the matched rate of $f=2$, and each is removed at the age $b/v_0$. The density at each parcel is estimated from about $40$ neighbouring parcels with the
Wendland $C^2$ kernel~\cite{dehnen2012}. Each parcel moves with the velocity $\bm j/\rho$ of
Eq.~(\ref{eq:flux}), in one explicit Euler step per emission. Sizes are taken about the centroid of the parcels for
the estimate and about that of the beads for the segment. With the source at rest this procedure
reproduces the closed form of Sec.~\ref{sec:rest} to within $0.3\,\%$.

\subsection{Rate dependence}
\label{sec:rate}
The fed chain with a fixed nozzle shrinks faster with the feed rate than Eq.~(2) of the Letter
implies. A different pressure law could raise $\alpha$ only by raising $p$ as well, which Eq.~(2) already overestimates, because the
balance behind the estimate ties the two exponents together. The relation between them holds for
a source at rest, without inertia, whenever the pressure depends on the local density alone and
the drag is linear. To derive it, we take the steady pile of $b$ beads fed at the rate $v_0$ and
enlarge all its lengths by a factor $\lambda$ while keeping its densities. The enlarged pile holds
$\lambda^3b$ beads, its pressure gradients are $\lambda$ times smaller and its areas $\lambda^2$
times larger, so that by Eq.~(\ref{eq:flux}) the flux through every sphere is $\lambda v_0$. It
is thus the steady pile of $\lambda^3b$ beads fed at the rate $\lambda v_0$, and
\begin{equation}
 \RAs(\lambda^3 b,\lambda v_0)=\lambda^2\RAs(b,v_0).
\end{equation}
Differentiating with respect to $\lambda$ at $\lambda=1$ shows that the local slopes
\begin{align}
 p&=\frac{\partial\ln\RAs}{\partial\ln b},\qquad \alpha=-\frac{\partial\ln\RAs}{\partial\ln v_0}
\intertext{obey}
 \alpha&=3p-2
\end{align}
at every length and rate.

At the matched rates the fed chain with a fixed nozzle has an $\alpha$ larger than $3p-2$. Because
the relation concerns local slopes, whereas we sample a few lengths and rates, we test it on
finite intervals. For a pair of lengths we take $p$ as the slope of $\ln\RAs$ against $\ln b$
between them, averaged over the three matched rates, and $\alpha$ as minus the slope against
$\ln v_0$ between the slowest and the fastest matched rate, averaged over the two lengths. The
difference $\alpha-(3p-2)$ is then $0.072$ for $b=160$--$480$ and $0.103$ for $b=480$--$960$. It remains when nearly all inertia is removed, because beads $16$ times lighter, whose $\alpha$ is
close to that of runs without inertia (Table~\ref{tab:exponents}), give $0.088$ from the rate
slope at $b=160$ and the length slope over $b=160$--$640$ at the matched rate of $f=2$.

At slower feed the difference does not stay positive. Taken between neighbouring rates for
$b=160$--$480$, it is $0.01$ between $v_0=0.14$ and $0.28$, which is indistinguishable from zero,
and $-0.08$ between $0.07$ and $0.14$. Towards slower feed, $\alpha$ hardly changes, while $p$ rises.
The difference thus changes sign with the rate, although the balance of a local pressure against
linear drag requires it to vanish at every length and rate, whatever the pressure law.

\subsection{Stress and removal of the oldest bead}
\label{sec:stress}
Equation~(2) of the Letter describes a pile that carries only an isotropic pressure and whose
oldest contour is removed at a sharp edge. Both are simplifications of the fed chain with a fixed
nozzle.

The fed chain carries tension along the surface of its pile, which an isotropic pressure does not
describe. In the shell $0.8\RA<r<1.15\RA$ about the centroid, the radial pressure exceeds the mean
of the two tangential components at $b=960$ and at each of the three matched rates. For a passive
$160$-bead coil without a nozzle this excess is consistent with zero.

The two simplifications act in opposite directions. To show this, we solve the radial balance
of pressure, stress and drag for the $320$-bead comparison in the Letter, at $v_0=1.101$ and with
the pressure law of Sec.~\ref{sec:pressure}.
We integrate it inward from the edge of the pile with a fourth-order Runge--Kutta scheme. With a sharp edge, the stress measured per bead at
$b=960$ compresses the pile and lowers its size from the $40\,\sigma^2$ of Eq.~(2) of the Letter
to $34\,\sigma^2$, whereas the fed chain has $39\,\sigma^2$. The oldest bead of the fed chain is
found over a range of distances from the centroid, as is its nozzle, so that only a fraction of
the feed crosses a given sphere. With the measured value of this fraction in place of the sharp edge, the bead
number is an outcome of the solution, which holds $415$ beads and has the size $69\,\sigma^2$
without the stress, and $366$ beads and $43\,\sigma^2$ with it. Each change moves the size by more
than the difference between Eq.~(2) of the Letter and the fed chain. This calculation therefore
shows that the estimate is sensitive to both simplifications but leaves the degree of their
cancellation undetermined.

\section{Movies}
\label{sec:movies}
The five movies show short runs of the Letter's model with inertia, made for display and rendered with
Makie.jl~\cite{danisch2021}. The driven
polymers restart from stored configurations of the production runs; the fed chain of Movie~S5 is
grown at its nozzle. No number in the paper is taken from the movies. Green beads are driven, at
$f=2$, and grey beads are passive. A pink disc marks the leading junction, or on the fed chain the
nozzle, and a white disc the trailing junction; a grey disc marks the oldest fed bead. The wire
cube and the floor grid only guide the eye.

\paragraph{Movie S1.} A passive chain, a fully driven chain and a held segment, compared on $320$ beads. Left: the
middle $320$ beads of a passive open chain with $N=400$. Middle: the $320$ driven beads of a fully driven open
chain with $N=322$. Right: a driven segment of $b=320$ beads between two $40$-bead tails. The other beads are drawn
faded. A strip below the panels plots the squared gyration radius of the $320$ beads.
Available at \url{https://syncandshare.desy.de/index.php/s/kapMp9FXtoq65i5}.

\paragraph{Movie S2.} Held segments on a ring and on an open chain, beside passive controls. All four polymers have
$N=400$. Top left: a ring with a driven segment of $b=200$ beads. Top right: a passive ring. Bottom left: an open
chain with a segment of the same length between two $100$-bead tails. Bottom right: a passive open chain.
Available at \url{https://syncandshare.desy.de/index.php/s/oZWCYTxpHnryx2S}.

\paragraph{Movie S3.} Stripes on the beads and on the contour of a held segment. Both panels show the same frames of
a driven segment of $b=80$ beads between two $40$-bead tails, of which the ten beads next to each junction are
drawn. Bead positions are averaged in time with a Gaussian weight of standard deviation $0.5$ time
units. Left: the beads, in dark and light green stripes of $8$ beads fixed to the bead labels $s$. Right: the
contour as a tube, in dark and light blue stripes of the same length fixed to the sliding coordinate
$\tilde s=s+v_0t$ of the Letter, with $v_0=1.101$ (Sec.~\ref{sec:corrections}); these stripes appear at the leading
junction and leave at the trailing one.
Available at \url{https://syncandshare.desy.de/index.php/s/TcsBiGEZPySZAoW}.

\paragraph{Movie S4.} Two held segments and a segment with a free leading end. Each panel shows an open chain with
$N=400$ and a driven segment of $b=320$ beads. Left: between two $40$-bead tails. Middle: with a single tail ahead.
Right: with a single tail behind, so that the leading end is free. A single tail has $79$ beads and leaves one
passive bead at the other end (Sec.~\ref{sec:protocol}). A strip below the panels plots $\RAs$ of the three
segments.
Available at \url{https://syncandshare.desy.de/index.php/s/8qFZnX9myBEbmkw}.

\paragraph{Movie S5.} A held segment beside a fed chain with a held nozzle, compared on $320$ beads.
Left: the segment between two $40$-bead tails of Movie~S4. Right: a fed chain without
drive, fed at $v_0=1.101$ through the held nozzle of Sec.~\ref{sec:protocol}, with a $40$-bead tail on
the nozzle. It keeps $320$ fed beads, as the oldest is removed at each addition. A strip below the
panels plots $\RAs$ of the $320$ driven or fed beads.
Available at \url{https://syncandshare.desy.de/index.php/s/bGSqQLZ3ZkNABNR}.

\bibliography{refs-arxiv}